\pdfoutput=1
\documentclass[letterpaper]{article}
\makeatletter

\twocolumn
\def\ninept{\def\baselinestretch{.95}\let\normalsize\small\normalsize}

\def\maketitle{\par
 \begingroup
 \def\thefootnote{}
 \def\@makefnmark{\hbox
 {$^{\@thefnmark}$\hss}}
 \if@twocolumn
 \twocolumn[\@maketitle]
 \else \newpage
 \global\@topnum\z@ \@maketitle \fi\@thanks
 \endgroup
 \setcounter{footnote}{0}
 \let\maketitle\relax
 \let\@maketitle\relax
 \gdef\thefootnote{\arabic{footnote}}\gdef\@@savethanks{}\gdef\@thanks{}\gdef\@author{}\gdef\@title{}\let\thanks\relax}

\def\@maketitle{\newpage
 \null
 \vskip 2em \begin{center}
 {\large \bf \@title \par} \vskip 1.5em {\large \lineskip .5em
\begin{tabular}[t]{c}\@name \\ \@address
 \end{tabular}\par} \end{center}
 \par
 \vskip 1.5em}

\def\title#1{\gdef\@title{\uppercase{#1}}}
\def\name#1{\gdef\@name{{\em #1}\\}}
\def\address#1{\gdef\@address{#1}}
\gdef\@title{\uppercase{title of paper}}
\gdef\@name{{\em Name of author}\\}
\gdef\@address{Address - Line 1 \\
               Address - Line 2 \\
               Address - Line 3}

\let\@@savethanks\thanks
\def\thanks#1{\gdef\thefootnote{}\@@savethanks{#1}}

\def\twoauthors#1#2#3#4{\gdef\@address{}
   \gdef\@name{\begin{tabular}{@{}c@{}}
        {\em #1} \\ \\
        #2\relax
   \end{tabular}\hskip 1in\begin{tabular}{@{}c@{}}
        {\em #3} \\ \\
        #4\relax
\end{tabular}}}

\def\@sect#1#2#3#4#5#6[#7]#8{
   \refstepcounter{#1}\edef\@svsec{\csname the#1\endcsname.\hskip 0.6em}
       \begingroup \ifnum #2=1\bf\centering
          {\interlinepenalty \@M
             \@svsec\uppercase{#8}\par}\else\ifnum #2=2\bf
          \noindent{\interlinepenalty \@M \@svsec #8\par}\else\it
          \noindent{\interlinepenalty \@M
             \@svsec #8\par}\fi\fi\endgroup
       \csname #1mark\endcsname{#7}\addcontentsline
         {toc}{#1}{\protect\numberline{\csname the#1\endcsname} #7}
     \@tempskipa #5\relax
     \@xsect{\@tempskipa}}

\def\abstract{\begin{center}
{\bf ABSTRACT\vspace{-.5em}\vspace{0pt}}
\end{center}}

\let\@copyrightnotice\relax

\newif\if@preprint\@preprintfalse
\@namedef{ds@preprint}{\global\@preprinttrue}
\@options
\def\ps@preprint{\def\mypage{}\let\@mkboth\@gobbletwo\def\@oddhead{}
  \def\@oddfoot{\rlap{\@toappear}\hfil\mypage\hfil
    \llap{\@copyrightnotice}
    \gdef\mypage{\thepage}\gdef\@toappear{}\gdef\@copyrightnotice{}}}

\if@preprint\ps@preprint
\else\ps@empty\fi

\def\thebibliography#1{\section{References}\list
 {[\arabic{enumi}]}{\settowidth\labelwidth{[#1]}\leftmargin\labelwidth
 \advance\leftmargin\labelsep
 \usecounter{enumi}}
 \def\newblock{\hskip .11em plus .33em minus .07em}
 \sloppy\clubpenalty4000\widowpenalty4000
 \sfcode`\.=1000\relax}

\long\def\@makecaption#1#2{
\vskip 10pt
\setbox\@tempboxa\hbox{#1. #2}
\ifdim \wd\@tempboxa >\hsize #1. #2\par \else \hbox
to\hsize{\hfil\box\@tempboxa\hfil}
\fi}

\def\fnum@figure{{\bf Fig.\ \thefigure}}
\def\fnum@table{{\bf Table \thetable}}

\makeatother

\usepackage{cite}

\usepackage{graphicx}

\usepackage{amsmath}

\usepackage{amssymb}
\usepackage{xspace}
\usepackage{bm}

\let\originalleft\left
\let\originalright\right
\renewcommand{\left}{\mathopen{}\mathclose\bgroup\originalleft}
\renewcommand{\right}{\aftergroup\egroup\originalright}

 \newcommand{\mat}[1]{\ensuremath{\mathbf{#1}}\xspace} \renewcommand{\vec}[1]{\ensuremath{\mathbf{#1}}\xspace}   

\newcommand{\parens}[1]{{\left(#1\right)}\xspace}
\newcommand{\brackets}[1]{{\left[#1\right]}\xspace}

\newcommand{\real}{\ensuremath{\mathbb{R}}\xspace}
\newcommand{\complex}{\ensuremath{\mathbb{C}}\xspace}

\newcommand{\setreal}{\ensuremath{\real}}
\newcommand{\setcomplex}{\ensuremath{\complex}}

\newcommand{\setvector}[2]{\ensuremath{#1^{#2 \times 1}}\xspace}
\newcommand{\setvectorcomplex}[1]{\setvector{\setcomplex}{#1}}

\newcommand{\setmatrix}[3]{\ensuremath{#1^{#2 \times #3}}\xspace}
\newcommand{\setmatrixcomplex}[2]{\setmatrix{\setcomplex}{#1}{#2}}

\newcommand{\ctrans}{\ensuremath{^{{*}}}\xspace}
\newcommand{\logtwo}[1]{\ensuremath{\mathrm{log}_{2}\parens{#1}}}
\newcommand{\abs}[1]{\ensuremath{\mathrm{abs}\parens{#1}}}

\DeclareMathOperator*{\expect}{\mathbb{E}\xspace}
\newcommand{\prob}[1]{\ensuremath{\mathbb{P}\brackets{#1}}\xspace}

\DeclareMathOperator*{\argmax}{argmax}
\newcommand{\st}{\ensuremath{\mathrm{s.t.~}}\xspace}
\newcommand{\opt}{\ensuremath{^{\star}}\xspace}

\newcommand{\snr}{\ensuremath{\mathsf{SNR}}\xspace}
\newcommand{\sinr}{\ensuremath{\mathsf{SINR}}\xspace}
\newcommand{\inr}{\ensuremath{\mathsf{INR}}\xspace}

\newcommand{\snrul}{\ensuremath{\snr_{\mathrm{UL}}}\xspace}
\newcommand{\snrdl}{\ensuremath{\snr_{\mathrm{DL}}}\xspace}
\newcommand{\sinrul}{\ensuremath{\sinr_{\mathrm{UL}}}\xspace}
\newcommand{\sinrdl}{\ensuremath{\sinr_{\mathrm{DL}}}\xspace}
\newcommand{\inrul}{\ensuremath{\inr_{\mathrm{UL}}}\xspace}
\newcommand{\inrdl}{\ensuremath{\inr_{\mathrm{DL}}}\xspace}

\newcommand{\Nt}{\ensuremath{N_\mathrm{t}}\xspace} \newcommand{\Nr}{\ensuremath{N_\mathrm{r}}\xspace}  

\newcommand{\thphtx}{\ensuremath{\parens{\thetatx,\phitx}}\xspace}
\newcommand{\thphrx}{\ensuremath{\parens{\thetarx,\phirx}}\xspace}
\newcommand{\thphtxrx}{\ensuremath{\parens{\thetatx,\phitx,\thetarx,\phirx}}\xspace}

\newcommand{\thetatx}{\theta_{\mathrm{tx}}\xspace}
\newcommand{\phitx}{\phi_{\mathrm{tx}}\xspace}

\newcommand{\thetarx}{\theta_{\mathrm{rx}}\xspace}
\newcommand{\phirx}{\phi_{\mathrm{rx}}\xspace}

\def\vf{{\vec{f}}}
\def\vw{{\vec{w}}}

\def\mH{{\mat{H}}}

\usepackage[acronym,nogroupskip,nonumberlist,nopostdot]{glossaries}

\newcommand{\steer}{\textsc{Steer}\xspace}
\newcommand{\steerp}{\textsc{Steer+}\xspace}

\newacronym{snr}{SNR}{signal-to-noise ratio}
\newacronym{sinr}{SINR}{signal-to-interference-plus-noise ratio}
\newacronym{inr}{INR}{interference-to-noise ratio}
\newacronym{sse}{SSE}{sum spectral efficiency}

\newacronym{rf}{RF}{radio frequency}
\newacronym{mmwave}{mmWave}{millimeter wave}

\newacronym[plural=BSs]{bs}{BS}{base station}

\newacronym{mimo}{MIMO}{multiple-input multiple-output}
\newacronym{upa}{UPA}{uniform planar array}

\newacronym{cdf}{CDF}{cumulative distribution function}

\newcommand{\mimo}{\gls{mimo}\xspace}
\newcommand{\figref}[1]{Fig.~\ref{#1}}

\usepackage{microtype}
\makeatletter
\long\def\@makecaption#1#2{\vskip\abovecaptionskip
  \setbox\@tempboxa\hbox{#1. #2}\ifdim \wd\@tempboxa >\hsize #1. #2\par \else \hbox to\hsize{\hfil\box\@tempboxa\hfil}\fi}
\makeatother

\providecommand{\hdl}{\ensuremath{\mathbf{h}_{\mathrm{DL}}}}
\providecommand{\hul}{\ensuremath{\mathbf{h}_{\mathrm{UL}}}}
\providecommand{\setP}{\ensuremath{\mathcal{P}}}
\providecommand{\setN}{\ensuremath{\mathcal{N}}}

\renewcommand{\abs}[1]{\ensuremath{\left|#1\right|}}
\renewcommand{\argmax}{\ensuremath{\operatorname*{arg\,max}}}

\providecommand{\Pdl}{\ensuremath{P_{\mathrm{DL}}}}
\providecommand{\Pul}{\ensuremath{P_{\mathrm{UL}}}}
\providecommand{\sigmadl}{\ensuremath{\sigma_{\mathrm{DL}}}}
\providecommand{\sigmaul}{\ensuremath{\sigma_{\mathrm{UL}}}}
\providecommand{\Rdl}{\ensuremath{R_{\mathrm{DL}}}}
\providecommand{\Rul}{\ensuremath{R_{\mathrm{UL}}}}
\providecommand{\Reff}{\ensuremath{R_{\mathrm{eff}}}}
\providecommand{\Reffbar}{\ensuremath{\bar{R}_{\mathrm{eff}}}}
\providecommand{\Rmax}{\ensuremath{R^{\max}}}
\providecommand{\Rkmax}{\ensuremath{R_k^{\max}}}

\providecommand{\vvartheta}{\ensuremath{\bm{\vartheta}}}
\providecommand{\thetatxone}{\ensuremath{\theta_{\mathrm{tx},1}}}
\providecommand{\phitxone}{\ensuremath{\phi_{\mathrm{tx},1}}}
\providecommand{\thetarxone}{\ensuremath{\theta_{\mathrm{rx},1}}}
\providecommand{\phirxone}{\ensuremath{\phi_{\mathrm{rx},1}}}
\providecommand{\thphtxone}{\ensuremath{\parens{\thetatxone,\phitxone}}}
\providecommand{\thphrxone}{\ensuremath{\parens{\thetarxone,\phirxone}}}
\providecommand{\thphtxrxone}{\ensuremath{\parens{\thetatxone,\phitxone,\thetarxone,\phirxone}}}

\providecommand{\Qq}{\ensuremath{Q_{\!q}}}
\providecommand{\Dk}{\ensuremath{\mathcal{D}_k}}
\providecommand{\Uk}{\ensuremath{\mathcal{U}_k}}

\title{Learned Beam Refinement for\\Full-Duplex Wireless Communication Systems}

\name{Ethan Y.~Ge and Ian P.~Roberts}
\address{Department of Electrical and Computer Engineering\\University of California, Los Angeles, CA, USA}

\begin{document}
\ninept
\setlength{\abovedisplayskip}{5pt plus 1.5pt minus 2pt}
\setlength{\belowdisplayskip}{5pt plus 1.5pt minus 2pt}
\setlength{\abovedisplayshortskip}{3pt plus 1pt minus 1.5pt}
\setlength{\belowdisplayshortskip}{4pt plus 1pt minus 1.5pt}
\maketitle

\begin{abstract}
Beamforming is a promising enabler of in-band full-duplex massive multiple-input multiple-output (MIMO) communication systems, yet designing effective beams in practice is often hindered by the high overhead of explicitly estimating high-dimensional self-interference channels.
Rather than explicitly estimate the full self-interference channel, we instead propose a closed-loop local beam refinement framework guided by a small sequence of scalar self-interference probing measurements.
Starting from conventional beam alignment, our framework combines a transformer neural process surrogate with upper-quantile probing and correlation-calibrated stopping to guide local probing and halt early while restricting refined service to directly measured beam pairs.
Decoupling self-interference prediction from the service interval allows a single trained model to adapt the number of probing measurements it takes based on both its observations and the interval length.
Simulations incorporating 28~GHz phased-array self-interference measurements demonstrate that our approach collects roughly 11 probing measurements across 625 candidate pairs on average over a 100-slot service interval to achieve 86.7\% median normalized effective sum spectral efficiency ($1.59\times$ half-duplex), outperforming \steerp, Gaussian-process Bayesian optimization, and fixed-budget policies.
\end{abstract}

\glsresetall

\section{Introduction} \label{sec:introduction}

In-band full-duplex operation can boost performance in wireless communication and sensing systems, yet remains difficult to realize in practical transceivers~\cite{sabharwal2014band}.
The primary bottleneck lies in suppressing the strong self-interference (SI) coupled between a transceiver's transmit and receive arrays.
In modern \gls{mmwave} and massive \mimo systems, accurate knowledge of the self-interference channel matrix $\mH$ can enable transmit and receive beams that steer deep nulls to suppress this coupling~\cite{lopez_analog_2022}.
However, because $\mH$ comprises propagation paths between every transmit and receive element, explicitly estimating its thousands of unknowns with analog arrays driven by a single \gls{rf} chain typically incurs prohibitive probing overhead.

Fortunately, 28~GHz phased-array measurements in~\cite{roberts_att_angular} showed that coupled self-interference exhibits strong angular sensitivity, often creating deep nulls within a few degrees of nominal beam-aligned directions.
Building on this observation, \steer~\cite{roberts_steer} bypassed explicit channel estimation by refining beams over a small angular neighborhood around conventional beam alignment, and \steerp~\cite{roberts_realworld} incorporated desired-link quality checks to safeguard \gls{sse}.
Yet both \steer and \steerp sweep candidate grids along a fixed radial order and stop based on heuristic thresholds, which can cause the required number of probing measurements to vary widely across user pairs.
In dynamic environments with finite channel coherence, every probing slot reduces the time available for data transmission, meaning excess or poorly targeted probing measurements can erode net full-duplex gains.

This trade-off between finding a deep self-interference null and preserving data transmission time motivates data-driven beam refinement that prioritizes promising directions rather than sweeping candidates in a fixed order.
While machine learning has accelerated half-duplex \gls{mmwave} beam alignment and tracking~\cite{alkhateeb2018deep,klautau20185g,yang2022bayesian,booth2019multi,ma2022deep}, full-duplex refinement must jointly preserve downlink and uplink gain while suppressing self-interference.
Recent full-duplex beamforming via implicit channel estimation~\cite{li2026site} accounts for probing overhead under fixed measurement budgets, but synthesizes serving beams without directly measuring their coupled self-interference or adapting the measurement count across user pairs.
In this paper, we instead combine a transformer neural process (TNP)~\cite{nguyen2022transformer} with upper-quantile probing and correlation-calibrated early stopping to guide sequential probing while restricting refined service to directly measured beam pairs.
Decoupling self-interference prediction from the service interval allows one trained model to adapt its measurement count across both user pairs and interval lengths without retraining, achieving a median effective rate of $1.59\times$ half-duplex using roughly 11 probing measurements across 625 candidates in simulations driven by 28~GHz phased-array self-interference measurements.

\section{System Model} \label{sec:system-model}

\begin{figure}[!t]
    \centering
    \includegraphics[width=0.66\columnwidth]{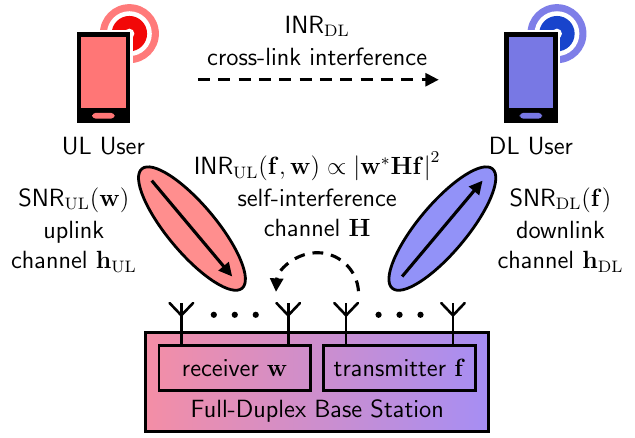}
    \caption{In-band full-duplex base station serving downlink and uplink users under self-interference $\mH$ and cross-link interference $\inrdl$.}
    \label{fig:system}
\end{figure}

We consider an in-band full-duplex massive \mimo \gls{bs} serving a single-antenna downlink user and a single-antenna uplink user across the same time-frequency resource (\figref{fig:system}).
The \gls{bs} employs separate transmit and receive phased arrays of $\Nt$ and $\Nr$ elements, respectively, each driven by a single \gls{rf} chain with unit-norm analog beamforming weights $\vf \in \setvectorcomplex{\Nt}$ and $\vw \in \setvectorcomplex{\Nr}$.
Steering the transmit and receive arrays toward azimuth-elevation directions $\thphtx$ and $\thphrx$ applies weights $\vf\thphtx$ and $\vw\thphrx$.
Letting $\hdl \in \setvectorcomplex{\Nt}$ and $\hul \in \setvectorcomplex{\Nr}$ denote the downlink and uplink channels, the resulting downlink and uplink \glspl{snr} are
\begin{equation} \label{eq:snr}
    \hspace{-0.35em}\snrdl(\vf) = \frac{\Pdl \abs{\hdl\ctrans \vf}^2}{\sigmadl^2}, \;
    \snrul(\vw) = \frac{\Pul \abs{\vw\ctrans \hul}^2}{\sigmaul^2},\hspace{-0.35em}
\end{equation}
where $\Pdl$ and $\Pul$ are the \gls{bs} and uplink user transmit powers, and $\sigmadl^2$ and $\sigmaul^2$ are the additive noise powers at the downlink user and \gls{bs} receiver, respectively.

Transmitting and receiving concurrently in-band inflicts self-interference from the \gls{bs} transmit array onto its own receive array across the \mimo channel $\mH \in \setmatrixcomplex{\Nr}{\Nt}$.
In general, $\mH$ comprises both quasi-static direct near-field coupling dictated by the colocated array geometry and multipath reflections from surrounding scatterers that vary with environmental dynamics~\cite{roberts_att_angular,roberts_realworld}.
For a given beam pair $(\vf, \vw)$, the strength of this coupled self-interference relative to the receiver noise floor is quantified by the uplink \gls{inr}
\begin{align} \label{eq:inr}
    \inrul(\vf, \vw) &= \frac{\Pdl \abs{\vw\ctrans \mH \vf}^2}{\sigmaul^2}.
\end{align}
Simultaneously, the uplink transmission induces cross-link interference at the downlink user with downlink \gls{inr} denoted by $\inrdl$, which depends solely on the inter-user channel and is independent of $(\vf, \vw)$ for single-antenna users.

Both self-interference at the \gls{bs} and cross-link interference at the downlink user degrade link quality during simultaneous transmission and reception.
Treating both interference terms as additive noise, the downlink and uplink \glspl{sinr} are
\begin{align}
    \sinrdl(\vf) &= \frac{\snrdl(\vf)}{1 + \inrdl}, \label{eq:sinr-dl} \\
    \sinrul(\vf, \vw) &= \frac{\snrul(\vw)}{1 + \inrul(\vf, \vw)}, \label{eq:sinr-ul}
\end{align}
yielding achievable downlink and uplink spectral efficiencies (in bps/Hz) of $\Rdl(\vf) = \logtwo{1 + \sinrdl(\vf)}$ and $\Rul(\vf, \vw) = \logtwo{1 + \sinrul(\vf, \vw)}$, with \gls{sse}
\begin{align} \label{eq:sse}
    R(\vf, \vw) &= \Rdl(\vf) + \Rul(\vf, \vw).
\end{align}
Inspecting~\eqref{eq:sinr-dl}--\eqref{eq:sse}, high full-duplex throughput requires beams $(\vf, \vw)$ that deliver strong main-lobe gain to both users while steering deep nulls to suppress $\inrul(\vf, \vw)$ to the noise floor.

\section{Learned Beam Refinement} \label{sec:method}

\begin{figure}[!t]
    \centering
    \includegraphics[width=\columnwidth]{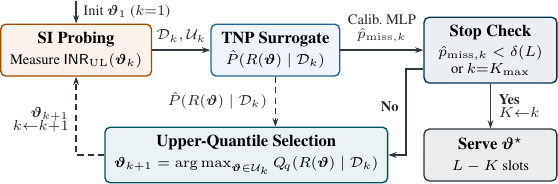}
    \caption{Closed-loop beam refinement combining local self-interference probing, TNP posterior inference, upper-quantile probing, and calibrated early stopping.}
    \label{fig:method}
\end{figure}

Rather than explicitly estimate $\mH$ or sweep a local beam grid along a fixed radial order with unpredictable probing overhead as in \steer~\cite{roberts_steer}, we instead formulate full-duplex beam refinement as a sequential beam search with adaptive early stopping over a finite service horizon.
Starting from conventional half-duplex beam alignment, the \gls{bs} probes a small sequence of candidate beam pairs locally without user feedback, using a TNP surrogate to infer unmeasured self-interference distributions and guide upper-quantile probing (\figref{fig:method}).
After each measurement, a calibrated stopping rule weighs potential rate gains against remaining data time, halting early while restricting service to directly measured beam pairs.

\subsection{Problem Formulation} \label{sec:formulation}

\begin{figure}[!t]
    \centering
    \includegraphics[width=0.99\columnwidth]{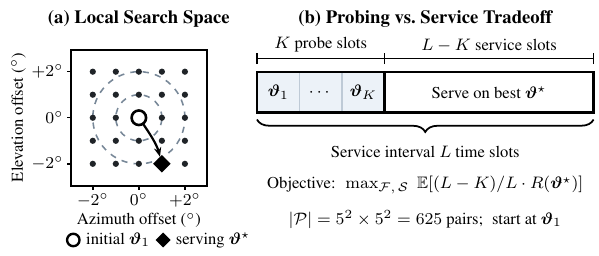}
    \caption{Local beam refinement around $\vvartheta_1$. (a)~Candidate grid $\setP$ ($5 \times 5$ directions per array, $\abs{\setP} = 625$). (b)~Division of service interval $L$ into $K$ probing and $L - K$ data slots.}
    \label{fig:timeline}
\end{figure}

Modern \gls{mmwave} and massive \mimo networks bypass explicit user channel estimation via codebook-based beam alignment, identifying initial steering directions $\vvartheta_1 \triangleq \thphtxrxone \in \setreal^4$ that provide strong desired-link \glspl{snr} while ignoring self-interference.
Because phased-array main lobes roll off gradually within a few degrees of boresight whereas coupled self-interference can vary sharply across angle, slight angular shifts around $\vvartheta_1$ often uncover deep self-interference nulls at modest desired-link loss~\cite{roberts_att_angular,roberts_steer}.
Following \steer~\cite{roberts_steer}, we therefore populate a discrete spatial neighborhood $\setN(\Delta\theta, \Delta\phi, \delta\theta, \delta\phi)$ spanning $\pm\Delta\theta$ in azimuth and $\pm\Delta\phi$ in elevation at resolution $(\delta\theta, \delta\phi)$ around each aligned direction, forming the candidate steering set
\begin{align} \label{eq:grid}
    \setP = \bigl(\thphtxone + \setN\bigr) \times \bigl(\thphrxone + \setN\bigr) \subset \setreal^4,
\end{align}
where $\setN \triangleq \{m\delta\theta : \abs{m} \le \lfloor\Delta\theta/\delta\theta\rfloor\} \times \{n\delta\phi : \abs{n} \le \lfloor\Delta\phi/\delta\phi\rfloor\}$ (\figref{fig:timeline}a).
For any candidate $\vvartheta = \thphtxrx \in \setP$, we write $\snrdl(\vvartheta)$, $\snrul(\vvartheta)$, $\inrul(\vvartheta)$, and $R(\vvartheta)$ for the link metrics evaluated at $\vf\thphtx$ and $\vw\thphrx$.
When desired links are dominated by line-of-sight propagation, $\snrdl(\vvartheta)$ and $\snrul(\vvartheta)$ across $\setP$ can be approximated from the nominal \glspl{snr} and known array radiation pattern~\cite{roberts_realworld}, whereas $\inrul(\vvartheta)$ is measured locally at the \gls{bs} in a single time slot without user feedback.

In practical deployments, multi-user scheduling, finite traffic bursts, and channel dynamics limit the service interval $L$ over which a given downlink-uplink user pair is served before beams are updated.
Suppose the \gls{bs} expends $K$ of these $L$ time slots ($K < L$) collecting probing measurements across $\setP$ before transmitting data during the remaining $L - K$ slots (\figref{fig:timeline}b).
Because probing carries no user data, serving on a chosen pair $\vvartheta\opt \in \setP$ yields an effective \gls{sse} of
\begin{align} \label{eq:reff}
    \Reff(\vvartheta\opt, K) &= \frac{L - K}{L}\, R(\vvartheta\opt),
\end{align}
where $K = 0$ corresponds to bypassing refinement and serving immediately on $\vvartheta_1$ across all $L$ slots.
Inspecting~\eqref{eq:reff}, each additional probing measurement can uncover a deeper self-interference null that increases $R(\vvartheta\opt)$, yet directly reduces the fraction $(L - K)/L$ of the service interval available for data transmission.

During active refinement ($K \in \{1, \dots, K_{\max}\}$), starting from the aligned pair $\vvartheta_1$, at each step $k$ the \gls{bs} measures $\inrul(\vvartheta_k)$ to update its observation set $\Dk = \bigl\{(\vvartheta_i,\allowbreak \inrul(\vvartheta_i))\bigr\}_{i=1}^k$, leaving $\Uk = \setP \setminus \{\vvartheta_1, \dots, \vvartheta_k\}$ unprobed.
To prevent unverified self-interference on the uplink, we restrict $\vvartheta\opt$ to directly measured pairs and seek a sequential probing policy $\mathcal{F}(\cdot)$ and causal stopping rule $\mathcal{S}(\cdot)$ solving
\begin{subequations} \label{eq:problem}
\begin{align}
    \max_{\mathcal{F}(\cdot),\, \mathcal{S}(\cdot)} \quad & \expect\!\left[\frac{L - K}{L}\, R(\vvartheta\opt)\right] \label{eq:problem-obj} \\
    \st \quad & \vvartheta\opt = \argmax_{\vvartheta \in \{\vvartheta_1, \dots, \vvartheta_K\}} R(\vvartheta), \label{eq:xhat} \\
    & \vvartheta_{k+1} = \mathcal{F}(\Dk) \in \Uk, \quad k = 1, \dots, K - 1, \label{eq:problem-probe} \\
    & K = \mathcal{S}\bigl(\{\Dk\},\, L\bigr) \in \{1, \dots, K_{\max}\}, \label{eq:problem-stop}
\end{align}
\end{subequations}
where the decision to halt at $K = k$ depends only on $\Dk$ and $L$ (while very brief horizons $L$ can bypass~\eqref{eq:problem} altogether with $K = 0$ and $\vvartheta\opt = \vvartheta_1$).
Normalizing~\eqref{eq:reff} by the neighborhood maximum $\Rmax \triangleq \max_{\vvartheta \in \setP} R(\vvartheta)$ defines the normalized effective \gls{sse} $\Reffbar \triangleq \Reff(\vvartheta\opt, K) / \Rmax$.

\subsection{Transformer Neural Process Surrogate} \label{sec:surrogate}

Solving~\eqref{eq:problem} under a tight probing budget requires inferring self-interference---and hence $R(\vvartheta)$---across hundreds of untested candidates in $\Uk$ from only $k$ scalar observations in $\Dk$.
Conventional per-episode Gaussian-process Bayesian optimization (GP-BO)~\cite{yang2022bayesian,srinivas2012information} typically fits a stationary spatial kernel anew for each user pair, relying on local angular smoothness without leveraging recurring coupling structure across the \gls{bs}'s colocated transmit and receive arrays.
To learn such recurring spatial structure across user pairs while accommodating variable-length observation sets $\Dk$, we employ a TNP~\cite{nguyen2022transformer} that embeds measured and unmeasured candidates into a shared token space.
Each candidate $\vvartheta \in \setP$ is represented by its four normalized angular offsets $\vvartheta - \vvartheta_1$ and desired-link metrics $(\Rdl(\vvartheta), \snrul(\vvartheta))$, omitting absolute steering angles to promote generalization across unseen user directions.
Each measured token in $\Dk$ additionally includes the log-scale baseline $\eta(\vvartheta_1) \triangleq 10\log_{10}\inrul(\vvartheta_1)$ and relative change $\Delta\eta(\vvartheta_i) \triangleq \eta(\vvartheta_i) - \eta(\vvartheta_1)$.

Two separate multilayer perceptrons (MLPs) map these measured and unmeasured token features into embeddings without positional encodings, preserving permutation invariance with respect to measurement ordering.
Subsequent transformer blocks apply self-attention among measured tokens in $\Dk$ and cross-attention from every unprobed candidate $\vvartheta \in \Uk$ to $\Dk$, scoring all remaining candidates in a single parallel forward pass (\figref{fig:method}).
To flexibly represent potentially skewed or multimodal uncertainty around deep self-interference nulls, the TNP output head parameterizes a three-component Gaussian mixture over $\Delta\eta(\vvartheta)$ for each $\vvartheta \in \Uk$, inducing marginal rate posteriors $\hat{P}(R(\vvartheta) \mid \Dk)$ via~\eqref{eq:sinr-ul}--\eqref{eq:sse}.
During offline training, we minimize negative log-likelihood over both randomly sampled measurement subsets and probing sequences selected by the model itself so predictions remain accurate during closed-loop refinement.

\subsection{Upper-Quantile Probing} \label{sec:probing}

Given the marginal posteriors $\hat{P}(R(\vvartheta) \mid \Dk)$, the probing policy $\mathcal{F}(\cdot)$ must decide which untested candidate in $\Uk$ to measure next.
Choosing the candidate with the lowest predicted self-interference often selects directions near the edges of $\setP$ where desired-link \gls{snr} rolls off, whereas maximizing expected \gls{sse} can overlook uncertain directions that may contain deep nulls.
To balance desired-link gain against optimistic self-interference suppression, at step $k$ we select the candidate maximizing the upper $q$-quantile of predicted \gls{sse}
\begin{align} \label{eq:acq}
    \vvartheta_{k+1} &= \mathcal{F}(\Dk) = \argmax_{\vvartheta \in \Uk} \Qq(R(\vvartheta) \mid \Dk),
\end{align}
where $q \in (0.5, 1)$ governs the exploration-exploitation trade-off.
Because $R(\vvartheta)$ in~\eqref{eq:sse} decreases monotonically with $\inrul(\vvartheta)$ for fixed desired-link \glspl{snr}, $\Qq(R(\vvartheta) \mid \Dk)$ maps directly to the lower $(1 - q)$-quantile of the TNP's three-component mixture over $\Delta\eta(\vvartheta)$, which we evaluate via one-dimensional bisection.

\subsection{Calibrated Adaptive Stopping} \label{sec:stopping}

While upper-quantile probing determines where to measure next, maximizing effective throughput in~\eqref{eq:reff} also requires deciding when to stop probing.
Fixing the number of probing measurements $K$ in advance is poorly suited to practical systems because the right amount of probing depends on both the local self-interference around $\vvartheta_1$ and the length of the service interval $L$.
First, self-interference across $\setP$ varies considerably from one user pair to the next: some neighborhoods contain a deep null that is found within just a few probing measurements---making further probing unnecessary---whereas nearly flat neighborhoods offer little room for improvement and others benefit from searching longer.
Second, the overhead of each probing measurement scales inversely with $L$: when $L$ is small, spending even $10$ slots on probing consumes a large share of the service interval, whereas when $L$ is large, extra measurements are easily amortized across hundreds of data slots.

Because the stopping decision depends on both the measurements $\Dk$ collected so far and the service interval $L$, training a separate stopping policy for each value of $L$ is cumbersome in practice.
Rather than tie the learned model to a specific $L$, we instead decouple self-interference prediction from $L$ by tracking the posterior probability that the best rate measured through step $k$, $\Rkmax \triangleq \max_{1 \le i \le k} R(\vvartheta_i)$, still falls short of the neighborhood maximum $\Rmax$ by more than a fraction $\epsilon$,
\begin{align} \label{eq:pmiss}
    p_{\mathrm{miss},k} &\triangleq \prob{\Rkmax < (1 - \epsilon)\,\Rmax \;\middle|\; \Dk},
\end{align}
where we set $\epsilon = 0.05$.

\begin{figure*}[!t]
\centering
\raisebox{-27.56274pt}{\includegraphics{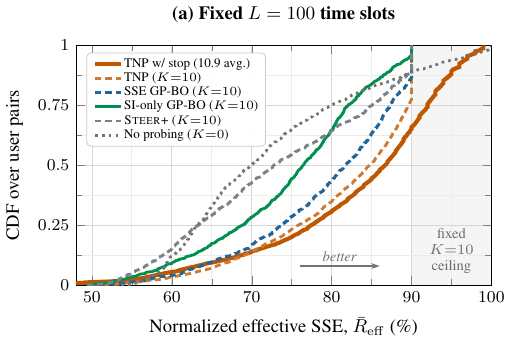}}\hfill \raisebox{-27.83606pt}{\includegraphics{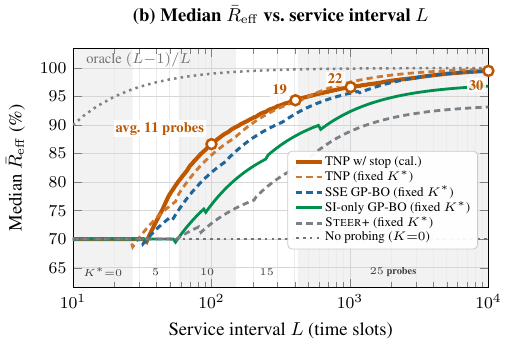}}
\caption{Simulated performance using $28$~GHz self-interference measurements across $1{,}000$ held-out user pairs ($16 \times 16$ phased arrays, $\abs{\setP} = 625$). (a)~Empirical CDF of normalized effective sum spectral efficiency $\Reffbar$ at $L = 100$ slots (fixed-budget methods use $K = 10$). (b)~Median $\Reffbar$ across service intervals $L \in [10, 10^4]$, where shaded bands denote optimal fixed budgets $K^*$ for TNP and circled markers indicate mean probing measurements under calibrated stopping.}
\label{fig:perf}
\end{figure*}

Because the TNP outputs marginal posteriors $\hat{P}(\cdot \mid \Dk)$ per candidate rather than a joint distribution across $\Uk$, treating unprobed candidates as statistically independent yields the plug-in estimate
\begin{align} \label{eq:pmiss_ind}
    \hat{p}_{\mathrm{miss},k}^{\mathrm{ind}} &= 1 - \prod_{\vvartheta \in \Uk} \Bigl(1 - \hat{P}\bigl(\Rkmax < (1 - \epsilon)\, R(\vvartheta) \mid \Dk\bigr)\Bigr).
\end{align}
In practice, however, candidate beams separated by $1^\circ$ share overlapping main lobes and sidelobes, inducing substantial spatial correlation in coupled self-interference across $\setP$.
Treating hundreds of correlated neighbors as independent draws in~\eqref{eq:pmiss_ind} tends to overestimate the miss probability and push $\hat{p}_{\mathrm{miss},k}^{\mathrm{ind}}$ toward unity, often leading to excessive probing.
To correct this overestimation~\cite{guo2017calibration}, a lightweight post-hoc calibration MLP trained on held-out probing sequences maps $\mathrm{logit}(\hat{p}_{\mathrm{miss},k}^{\mathrm{ind}})$, measurement step $k$, best observed rate $\Rkmax$, and steps elapsed since $\Rkmax$ last improved to a calibrated estimate $\hat{p}_{\mathrm{miss},k}$.
Terminating once $\hat{p}_{\mathrm{miss},k} < \delta(L)$ (or at $k = K_{\max}$) allows one trained model to serve arbitrary horizons $L$, where $\delta(L)$ is selected offline via one-dimensional search on held-out user pairs and $\delta(L) = \infty$ bypasses refinement ($K = 0$, $\vvartheta\opt = \vvartheta_1$) on brief windows.

\section{Evaluation Setup} \label{sec:setup}

Following \steer~\cite{roberts_steer}, we evaluate our framework using 28~GHz phased-array self-interference measurements~\cite{roberts_att_angular} while simulating user links, beam alignment, and service intervals.
Self-interference was measured in an anechoic chamber between two colocated $16 \times 16$ half-wavelength \glspl{upa} across $105$-beam transmit and receive codebooks spanning $[-56^\circ, 56^\circ]$ in azimuth and $[-24^\circ, 24^\circ]$ in elevation at $8^\circ$ spacing, yielding $11{,}025$ initial beam pairs with $13.0$~dB median $\inrul$.
Treating each codebook pair as $\vvartheta_1$, we form a refinement grid $\setP$ with $\Delta\theta = \Delta\phi = 2^\circ$ and $\delta\theta = \delta\phi = 1^\circ$ ($\abs{\setP} = 625$ candidates).
Desired links use $10$~dB nominal \glspl{snr} with $\inrdl = 0$ ($R_{\mathrm{HD}} = 3.46$~bps/Hz), scaled off-boresight by the planar-array power pattern $g^2 \in [0, 1]$.

To test generalization across unseen receive directions, we split $85$ receive beams ($8{,}925$ pairs) into $6{,}232$ training, $890$ validation, $445$ calibration (stopping MLP), $445$ threshold-selection ($\delta(L)$ and $K^*$), and $913$ confirmation pairs, and evaluate on $1{,}000$ pairs from $10$ held-out receive beams spanning elevations ($1{,}050$ pairs; the remaining $10$ beams at $-24^\circ$ are held out separately).
Validation tunes $q$ over $\{0.80, \dots, 0.99\}$ per seed (selecting $q \in \{0.95, 0.975\}$) and the GP-BO isotropic RBF kernel (length scale $2.5^\circ$, noise variance $10^{-2}$).
The TNP uses four transformer blocks (dimension $128$, four heads) across six independent seeds without ensembling (pooling single-seed test runs), paired with a $64 \times 64$ ReLU stopping MLP trained via binary cross-entropy up to $K_{\max} = 51$.
Under identical measured-pair serving, we compare against four baselines: (i)~no refinement ($K = 0$), (ii)~radial \steerp~\cite{roberts_realworld}, (iii)~SI-only GP-BO~\cite{yang2022bayesian,srinivas2012information} minimizing predicted $\inrul$ after five farthest-point warmup probes beyond $\vvartheta_1$, and (iv)~\gls{sse}-aware GP-BO using our upper-quantile probing and calibrated stopping.

\section{Numerical Results} \label{sec:results}

In \figref{fig:perf}a, we plot the empirical \gls{cdf} of $\Reffbar$ across the $1{,}000$ held-out user pairs over a service interval of $L = 100$ time slots, where fixed-budget baselines collect $K = 10$ probing measurements.
Skipping refinement ($K = 0$) leaves self-interference unmitigated and yields a median $\Reffbar$ of $70.0\%$, while radial \steerp and SI-only GP-BO reach $72.8\%$ and $76.4\%$, respectively.
Radial \steerp can miss deeper nulls located outside its first $10$ radial steps, whereas SI-only GP-BO often probes peripheral candidates where desired-link \gls{snr} degrades.
Accounting for desired-link roll-off via upper-quantile probing raises fixed-budget \gls{sse} GP-BO to $81.7\%$ median $\Reffbar$, and replacing the stationary kernel with our learned TNP increases the median further to $84.7\%$.

Pairing upper-quantile probing with calibrated early stopping improves \gls{sse} GP-BO to $84.0\%$ median $\Reffbar$ ($8.7$ probes on average) and brings the TNP to $86.7\%$ using an average of $10.9$ probing measurements.
At this operating point, calibrated TNP suppresses median self-interference by over $14$~dB and delivers $1.59\times$ the half-duplex rate $R_{\mathrm{HD}}$.
Whereas uncalibrated stopping via~\eqref{eq:pmiss_ind} continues probing past $K = 10$ and degrades $\Reffbar$, post-hoc calibration halts early on favorable channels and allows roughly one-third of episodes to exceed the $90\%$ ceiling of fixed $K = 10$ policies.

To examine sensitivity to the service interval, we plot median $\Reffbar$ in \figref{fig:perf}b across $L = 10$ to $10^4$ time slots.
As $L$ grows from brief intervals to long service windows, the optimal fixed TNP budget steps upward from $K^* = 0$ ($L \le 26$) to $K^* = 25$ ($L {}\ge{} 420$) probing measurements, whereas a single calibrated TNP adaptively scales its mean measurement count from $0$ up to $30$.
Across moderate intervals ($L \in [50, 500]$), calibrated TNP outperforms all fixed-budget baselines (and remains ahead of the non-TNP baselines past $L = 10^3$), and at $L = 10^4$ it reaches $99.5\%$ median $\Reffbar$---within $0.3$ percentage points of fixed-budget TNP ($K^* = 25$) and matching fixed-budget \gls{sse} GP-BO ($K^* = 51$) while collecting $40\%$ fewer probing measurements ($30$ on average).
Varying the scalar threshold $\delta(L)$ thus adapts exploration depth directly to the service interval $L$---skipping probing when overhead outweighs rate gains and searching deeper on stationary links---without retraining.

\begin{figure}[!t]
\centering
\includegraphics{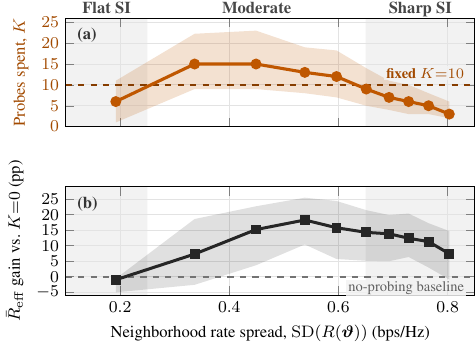}
\caption{Per-channel adaptive stopping of calibrated TNP at $L = 100$ across deciles of neighborhood rate standard deviation $\mathrm{SD}(R(\vvartheta))$ (lines and shaded bands denote medians and interquartile ranges). (a)~Probing measurements $K$ versus neighborhood spread. (b)~Corresponding percentage-point gain in $\Reffbar$ relative to $K = 0$.}
\label{fig:structure}
\end{figure}

While \figref{fig:perf}b shows how calibrated stopping adapts to the service interval $L$, in \figref{fig:structure} we examine how it adapts across user pairs at fixed $L = 100$ by grouping held-out neighborhoods into deciles of the rate standard deviation $\mathrm{SD}(R(\vvartheta))$ across $\setP$.
Calibrated TNP collects a median of only $3$--$9$ probing measurements on high-spread neighborhoods and $6$ on flat neighborhoods, while taking $12$--$15$ measurements on moderate-spread channels to achieve median $\Reffbar$ gains of up to $18$ percentage points over $K = 0$.
Neighborhoods with large rate variations typically contain deep nulls that are found within a few probing measurements, causing $\hat{p}_{\mathrm{miss},k}$ to drop quickly, whereas nearly flat profiles offer little potential gain and likewise trigger early stopping (incurring only a modest $-1.0$ percentage-point median overhead on the flattest decile while verifying flatness).
On intermediate channels, by contrast, our policy continues probing where additional measurements recover substantial uplink \gls{sinr}.

Finally, practical deployment must weigh these probing gains against online compute latency relative to the slot duration.
With standard GPU inference optimizations---reusing the fixed candidate embeddings across steps, running in half precision, and reducing kernel-launch overhead---each full TNP decision step (prediction, next-probe selection, and stopping check) takes $0.49$~ms on a desktop GPU (NVIDIA RTX~4090), or ${\approx}5.3$~ms across an average $10.9$-probe search, with virtually no loss in performance (within $0.07$ percentage points across all $1{,}000$ test pairs).
By comparison, an unoptimized PyTorch implementation takes $6.1$--$6.3$~ms per step on GPU (due to small-batch launch overhead) and $3.4$--$3.7$~ms on CPU (AMD Ryzen~9 7950X3D), versus $0.45$--$0.85$~ms for \gls{sse} GP-BO and under $0.1$~ms for \steerp.
Thus, optimized TNP matches GP-BO compute time; while $0.49$~ms per step exceeds a single $0.125$~ms $28$~GHz 5G~NR slot without dedicated base-station hardware acceleration, it readily supports millisecond-scale beam-management intervals and quasi-static indoor or fixed-wireless coherence windows lasting tens to hundreds of milliseconds.

\section{Conclusion} \label{sec:conclusion}

We formulated learned beam refinement for full-duplex massive \mimo systems over a finite service interval, restricting service to directly measured beam pairs.
Pairing a TNP surrogate with upper-quantile probing and calibrated stopping leverages recurring coupling structure while decoupling self-interference prediction from the interval length $L$.
Evaluations with 28~GHz phased-array measurements showed that one calibrated model outperforms \steerp, GP-BO, and fixed-budget baselines across channel conditions and interval lengths without retraining.
Future work includes online adaptation to time-varying scatterers, hardware acceleration for sub-millisecond slots, and extensions to noisy probing and cross-link interference.

\let\oldthebibliography\thebibliography
\renewcommand{\thebibliography}[1]{\oldthebibliography{#1}\setlength{\itemsep}{0pt plus 0.3pt}\setlength{\parskip}{0pt}\setlength{\parsep}{0pt}\clubpenalty=150
  \widowpenalty=150
}

\end{document}